\documentclass[aps,pra,preprint,superscriptaddress,nofootinbib,longbibliography]{revtex4-2}

\usepackage{amsmath,amssymb,amsthm}
\usepackage{bm}
\usepackage{graphicx}
\usepackage{xcolor}
\usepackage{tikz}
\usepackage{pgfplots}
\pgfplotsset{compat=1.17}
\usetikzlibrary{positioning,calc,decorations.pathreplacing}
\usepackage{hyperref}
\hypersetup{colorlinks=true,allcolors=blue!45!black}

\providecommand{\texorpdfstring}[2]{#1}



\newcommand{\czI}[3]{\draw[blue!70,line width=0.9pt](#1,#2)--(#1,#3);%
  \fill[blue!70](#1,#2)circle(1.6pt)(#1,#3)circle(1.6pt);}
\newcommand{\czII}[3]{%
  \pgfmathsetmacro{\czxl}{#1-0.10}\pgfmathsetmacro{\czxr}{#1+0.10}%
  \draw[red!75,line width=0.9pt](\czxl,#2)--(\czxl,#3);%
  \draw[red!75,line width=0.9pt](\czxr,#2)--(\czxr,#3);%
  \fill[red!75](\czxl,#2)circle(1.6pt)(\czxl,#3)circle(1.6pt)%
    (\czxr,#2)circle(1.6pt)(\czxr,#3)circle(1.6pt);}

\newtheorem{theorem}{Theorem}
\newtheorem{proposition}{Proposition}
\newtheorem{lemma}{Lemma}
\newtheorem{corollary}{Corollary}
\theoremstyle{definition}
\newtheorem{definition}{Definition}
\theoremstyle{remark}
\newtheorem*{conjecture*}{Conjecture}

\newcommand{\Fq}{\mathbb{F}_q}
\newcommand{\wts}{\mathrm{wt}_s}
\newcommand{\wt}{\mathrm{wt}}
\newcommand{\VS}{\mathcal{V}_{G}}
\newcommand{\VQ}{\mathcal{V}_{\mathcal{Q}}}
\newcommand{\Cp}{\mathcal{C}'}
\newcommand{\Cc}{\mathcal{C}}
\newcommand{\Wc}{\mathcal{W}}
\newcommand{\Gam}{\Gamma}
\newcommand{\Ginf}{\Gam_\infty}
\newcommand{\bc}{\mathbf{c}}
\newcommand{\bx}{\mathbf{x}}
\newcommand{\bzz}{\mathbf{z}}
\newcommand{\bz}{\mathbf{0}}
\newcommand{\ev}{\mathbf{e}}
\newcommand{\cz}{\mathbf{c}_0}
\newcommand{\dfree}{d_{\mathrm{free}}}
\newcommand{\dgr}{d_{\mathrm{graph}}}
\newcommand{\dcl}{d_{\mathrm{class}}}
\newcommand{\Band}{\mathcal{B}}
\newcommand{\dist}{\mathrm{dist}}
\newcommand{\supp}{\operatorname{supp}}

\begin{document}

\title{Gate range controls code distance in diagonal AME stitching}

\author{Yinzi Xiao}
\affiliation{Paderborn University, Computer Science Department, Germany}
\author{Johannes Bl\"omer}
\affiliation{Paderborn University, Computer Science Department, Germany}
\author{Zahra Raissi}
\affiliation{Paderborn University, Computer Science Department, Germany}
\affiliation{Department for Quantum Technology, University of M\"unster, 48149 M\"unster, Germany}
\author{Stanis\l{}aw So\l{}tan}
\affiliation{Paderborn University, Computer Science Department, Germany}

\date{December 24, 2026}

\begin{abstract}
Absolutely maximally entangled (AME) states can yield quantum codes that saturate
the quantum Singleton bound.
We study whether small codes derived from these states can be stitched into larger
codes whose distance grows with the number of qudits $n$.
We couple these small code blocks through a one-dimensional circuit of diagonal
controlled-phase gates with periodic boundary conditions, using the
codeword-stabilized (CWS) framework.
We show that the resulting stitched codes satisfy $d\le2R+1$
independently of circuit depth, where $R$, the gate range, is the largest cyclic separation of interacting qudits.
A four-layer qutrit example based on AME$(4,3)$ has distance exactly four as the number of blocks grows.
More generally,  for the fixed periodic couplings we study, we prove that the eventual
distance is the logical free distance, the minimum weight of a finite line operator with nonzero logical action.
\end{abstract}
\maketitle
\tableofcontents

\section{Introduction}\label{sec:intro}\label{sec:related}
A pure state is absolutely maximally entangled (AME) when every marginal on at most
half its parties is maximally mixed~\cite{scott2004,helwig2012ame}.
These correlations connect multipartite entanglement to quantum error correction~\cite{raissi2018ame}.
An AME$(n,q)$ stabilizer state is a pure $[[n,0,\lfloor n/2\rfloor+1]]_q$ code;
for even $n$, shortening produces quantum maximum-distance-separable (QMDS) codes~\cite{alsina2021ame,raissi2020codes},
which saturate the quantum Singleton bound~\cite{knilllaflamme1997,rains1999}.
Such resources also appear in quantum-repeater constructions~\cite{alsina2021ame}.
Their large distance, however, requires correlations across distant parties.

Pastawski et al.\ construct holographic quantum codes by contracting perfect
tensors, which correspond to AME states, into a tensor network~\cite{pastawski2015holographic}.
Inspired by this use of small entangled resources~\cite{RaissiKarimipour2017}, we ask whether local gates can
combine small AME-derived codes into a family whose distance grows with the number of qudits $n$.
We couple the blocks through a one-dimensional circuit of weighted controlled-phase
gates with periodic boundary conditions.
These gates are diagonal in the computational basis, and we call this procedure \emph{diagonal stitching}.
A graph state and a classical linear code specify the code space in the
codeword-stabilized (CWS) representation~\cite{cross2009cws,chen2008nonbinary,looi2008,KovalevDumerPryadko2011}.
In the CWS description, we ask whether the distance of the stitched codes stays bounded as $n$ grows.

Similar questions have been studied for other stabilizer code families. Bravyi and Terhal establish constant-distance bounds for one-dimensional stabilizer
codes with geometrically local generators~\cite{bravyiterhal2009},
with related two-dimensional storage tradeoffs in Ref.~\cite{bravyipoulinterhal2010}.
Here the locality assumption is placed on the circuit, while a classical code
specifies the logical labels.
Forney, Grassl, and Guha study quantum convolutional codes, defined by repeating
stabilizer constraints along a chain~\cite{forneygrasslguha2007}.
Their tail-biting codes are obtained by imposing periodic boundary conditions to form finite rings.

In our diagonal stitching setting, we first look at the four-layer \emph{brickwall} construction.
One layer contains gates that prepare the $[[3,1,2]]_3$ code obtained by shortening
AME$(4,3)$ on every three consecutive qutrits; the four layers repeat this pattern along
the ring, each shifted by one site (Fig.~\ref{fig:construction}).
We show that this construction has distance exactly four for every number of blocks
$N\ge3$.
More generally, for stitched codes encoding at least one qudit,
we prove $d\le2R+1$ (Theorem~\ref{cor:nogo}), where $R$ is the gate range (Sec.~\ref{sec:range});
the bound does not depend on the circuit depth or the number of layers.
For periodic families that generalize the brickwall construction (Sec.~\ref{sec:band}), we determine the eventual distance exactly.
Once the ring is long enough, the distance equals the logical free distance, the least
weight of a finite operator with nonzero logical action on the infinite chain obtained
by unwrapping the ring (Theorem~\ref{thm:logical-free}).
If the range grows with $n$, the distance can grow as well; a generalized Shor code
with $R=(\sqrt n-1)/2$ has $d=\sqrt n$ (Appendix~\ref{app:shor}).

\section{Preliminaries}\label{sec:prelim}
\subsection{Graph states and the symplectic picture}\label{sec:prelim-graph}
Throughout the CWS analysis, let $q$ be prime,\footnote{Prime-power
dimensions can also be treated using finite-field Pauli operators and the
field trace; we restrict to prime $q$ for uniform notation.}
$\Fq$ the field of $q$ elements, and $\omega=e^{2\pi i/q}$.
The single-qudit Pauli operators are $X|x\rangle=|x+1\rangle$ and
$Z|x\rangle=\omega^x|x\rangle$, with arithmetic in $\Fq$.
For $\bx,\bzz\in\Fq^n$, the operator
$X^{\bx}Z^{\bzz}=\bigotimes_iX_i^{x_i}Z_i^{z_i}$ has \emph{symplectic label}
$[\bx\mid\bzz]\in\Fq^{2n}$.
For a vector $\bx$, let $\supp\bx=\{i:x_i\ne0\}$ and
$\wt(\bx)=|\supp\bx|$.
The operator $X^{\bx}Z^{\bzz}$ has \emph{symplectic weight} $\wts([\bx\mid\bzz])=|\supp\bx\cup\supp\bzz|$.
Two operators commute when their labels' \emph{symplectic product}
$\bx\cdot\bzz'-\bzz\cdot\bx'=0$.

In this paper we consider only graphs with weights in $\Fq$ and no self-loops.
Such a graph on $n$ vertices is described by its adjacency matrix $\Gam\in\Fq^{n\times n}$, which is symmetric with zero diagonal ($\Gam_{ij}=\Gam_{ji}$, $\Gam_{ii}=0$).
The \emph{graph state} is
$|G\rangle=\prod_{i<j}\mathrm{CZ}_{ij}^{\Gam_{ij}}|+\rangle^{\otimes n}$,
where
$|+\rangle=q^{-1/2}\sum_x|x\rangle$, and
$\mathrm{CZ}|x,y\rangle=\omega^{xy}|x,y\rangle$~\cite{hein2004graph,helwig2013ame}.
The graph state is stabilized by the $n$ independent \emph{vertex operators}
$K_i=X_i\prod_jZ_j^{\Gam_{ij}}$~\cite{Raissi_2022}.
Let $I$ be the $n\times n$ identity matrix.
The labels $[\ev_i\mid\ev_i\Gam]$ of the vertex operators are the rows of $[I\mid\Gam]$, where $\ev_i$ is the $i$th standard basis vector.
For $\mathbf{a}\in\Fq^n$, the product $\prod_iK_i^{a_i}$ has label
$\mathbf{a}[I\mid\Gam]=[\mathbf{a}\mid\mathbf{a}\Gam]$.
Thus the \emph{stabilizer space} of the state is
\begin{equation}\label{eq:VS}
  \VS=\{[\mathbf{a}\mid\mathbf{a}\Gam]:\mathbf{a}\in\Fq^n\}.
\end{equation}

For the graph families considered below, vertices are indexed by the ring $\mathbb Z_n$ or by $\mathbb Z$, and $\dist(i,j)$ is the least number of steps $\pm1$ from $i$ to $j$.
The degree of vertex $i$ is defined as $\deg(i)=|\{j:\Gam_{ij}\ne0\}|$.
The \emph{bandwidth} of $\Gam$ is the largest $\dist(i,j)$ with $\Gam_{ij}\ne0$; every degree is at most twice the bandwidth.
The graph is \emph{$p$-periodic} if $\Gam_{i+p,j+p}=\Gam_{ij}$ for all $i,j$.

\subsection{\texorpdfstring{$m$}{m}-uniformity and CWS graph codes}\label{sec:prelim-cws}
A pure state is \emph{$m$-uniform} when every marginal on at most $m$ qudits is maximally mixed~\cite{Goyeneche_2018}.
The \emph{uniformity} of a state is the largest such $m$.
From here on, $m$ denotes the uniformity of the graph state $|G\rangle$.
For a graph state, it satisfies~\cite{scott2004,sudevan2025muniform}
\begin{equation}\label{eq:muniform}
  m=\min_{\mathbf{a}\ne0}\wts([\mathbf{a}\mid\mathbf{a}\Gam])-1.
\end{equation}

A \emph{codeword-stabilized (CWS) graph code} combines the graph state $|G\rangle$
with a linear code $\Cc\subseteq\Fq^n$~\cite{cross2009cws,chen2008nonbinary,looi2008}:
$\mathcal Q=\mathrm{span}\{Z^{\bc}|G\rangle:\bc\in\Cc\}$,
which encodes $k=\dim\Cc$ logical qudits.
We write $(\Gam,\Cc)$ for this code.
A vertex operator stabilizes $|G\rangle$, but on the codeword $Z^{\bc}|G\rangle$
it has eigenvalue $\omega^{-c_i}$.
The product $\prod_iK_i^{a_i}$ therefore has eigenvalue $\omega^{-\mathbf{a}\cdot\bc}$,
which equals $1$ on every codeword exactly when $\mathbf{a}\in\Cc^\perp$, where
$\Cc^\perp=\{\mathbf{a}\in\Fq^n:\mathbf{a}\cdot\bc=0\ \text{for all }\bc\in\Cc\}$ is the dual code.
The stabilizer space of the code is
$\VQ=\{[\mathbf{a}\mid\mathbf{a}\Gam]:\mathbf{a}\in\Cc^\perp\}$.
Let $\Cp=\{[\bz\mid\bc]:\bc\in\Cc\}$ be the space of the operators $Z^{\bc}$,
and let $\Wc=\VS+\Cp$ be the normalizer of $\VQ$ (Appendix~\ref{app:criterion}).
For $\Cc\ne\{0\}$, the code has distance~\cite{gottesman1997,nielsenchuang2010,ketkar2006}
\begin{equation}\label{eq:cwsdist}
  d=\min_{w\in\Wc\setminus\VQ}\wts(w).
\end{equation}
The elements of $\Wc\setminus\VQ$ are the \emph{logical operators} of the code.
Each element of $\Wc$ is a \emph{word} $[\mathbf{a}\mid\mathbf{a}\Gam+\bc]$ with a unique pair $(\mathbf{a},\bc)$, so $\Wc\setminus\VQ$ splits
into a \emph{graph sector}, with $\bc=0$ and $\mathbf{a}\notin\Cc^\perp$, and a
\emph{classical sector}, with $\bc\ne0$.
Their minimum weights are
\begin{align}
  \dgr&=\min_{\mathbf{a}\notin\Cc^\perp}\wts([\mathbf{a}\mid\mathbf{a}\Gam]),\nonumber\\
  \dcl&=\min_{\bc\in\Cc\setminus0,\,\mathbf{a}}\wts([\mathbf{a}\mid\mathbf{a}\Gam+\bc]).\label{eq:sectors}
\end{align}
\begin{proposition}[CWS sector decomposition]\label{thm:t3}
Let $m$ be the uniformity of $|G\rangle$.
For $\Cc\ne\{0\}$, $d=\min(\dgr,\dcl)$ and $\dgr\ge m+1$.
Hence $d\ge m+1$ exactly when $\dcl\ge m+1$; in that case $d=m+1$ exactly when
$\dgr=m+1$ or $\dcl=m+1$.
\end{proposition}
\begin{proof}
The first claim holds because $\Wc\setminus\VQ$ is the disjoint union of the two
sectors, whose minimum weights are $\dgr$ and $\dcl$.
The second follows from Eq.~\eqref{eq:muniform}, since $\mathbf{a}\notin\Cc^\perp$ implies $\mathbf{a}\ne0$.
\end{proof}

The code is \emph{pure}, or \emph{nondegenerate}, when every nonzero element of $\VQ$ has weight at least $d$, and \emph{degenerate} otherwise.
Since $\VQ\subseteq\VS$, Eq.~\eqref{eq:muniform} gives weight at least $m+1$ to every nonzero element of $\VQ$, so the code is pure whenever $d=m+1$.

\subsection{AME states and shortening}\label{sec:prelim-ame}
An \emph{absolutely maximally entangled} state AME$(n,q)$ is a pure state for which
every marginal on at most half of its $n$ qudits is maximally mixed;
equivalently, it is $\lfloor n/2\rfloor$-uniform~\cite{helwig2012ame,helwig2013ame,goyeneche2015}.
A stabilizer AME$(n,q)$ state is therefore a pure
$[[n,0,\lfloor n/2\rfloor+1]]_q$ code~\cite{scott2004}.
\emph{Shortening} measures one party of the state in the computational basis, and the remaining $n-1$ parties carry an
$[[n-1,1,\lfloor n/2\rfloor]]_q$ code~\cite{alsina2021ame,raissi2020codes}.
A stabilizer AME state is locally Clifford equivalent to a graph state~\cite{schlingemann2002,grasslklappeneckerroetteler2002}, which is again an AME state; we therefore shorten graph states directly.
For a graph state $|G\rangle$ with vertex set $V$, let $v\in V$ and let
$\gamma_v=\Gam_{v,V\setminus\{v\}}$ be row $v$ of the adjacency matrix
restricted to the surviving vertices.
Depending on its outcome $s$, a $Z$-basis measurement at $v$ gives one of the $q$ normalized states
\begin{equation}\label{eq:graph-shortening}
  |G_s\rangle=\sqrt q\;\;{}_v\langle s|G\rangle=Z^{s\gamma_v}|G\setminus v\rangle,\qquad s=0,\dots,q-1,
\end{equation}
where $G\setminus v$ is obtained by deleting $v$ and its incident
edges~\cite{hein2004graph,helwig2013ame}.
When $\gamma_v\ne0$, these $q$ states are orthonormal and span the CWS code
$(\Gam\setminus v,\mathrm{span}\{\gamma_v\})$ with $k=1$.

\paragraph*{Example: AME$(4,3)$ to $[[3,1,2]]_3$.}
The base code used in Sec.~\ref{sec:example} is obtained by shortening
AME$(4,3)$~\cite{raissi2020codes}.
We use zero-based site labels and define
$F|x\rangle=3^{-1/2}\sum_y\omega^{xy}|y\rangle$.
Consider the AME$(4,3)$ state (cf. Eq.~(1) of Ref.~\cite{Burchardt_2020} with the first two parties exchanged)
$|\Omega\rangle=3^{-1}\sum_{i,j\in\mathbb F_3}|i,j,i+j,i+2j\rangle$.
Applying Eq.~(10) of Ref.~\cite{RevisZakaryanRaissi2025} in reverse (see also Sec.~VI of Ref.~\cite{Raissi_2020}), we obtain the graph state
$F_2F_3|\Omega\rangle$ with adjacency matrix
\begin{equation}\label{eq:ame43}
  \Gam_{\mathrm{AME}}=
  \begin{pmatrix}0&0&1&1\\0&0&1&2\\1&1&0&0\\1&2&0&0\end{pmatrix}
  \quad\text{over }\mathbb F_3.
\end{equation}

Shortening at vertex $0$ deletes its row and column.
After relabelling the surviving sites $1,2,3$ as $0,1,2$, the base graph has
\begin{equation}\label{eq:basecode}
  \Gam_{\mathrm{base}}=
  \begin{pmatrix}0&1&2\\1&0&0\\2&0&0\end{pmatrix}
  \quad\text{over }\mathbb F_3,
\end{equation}
and $\gamma_0=(0,1,1)$.
The measurement outcomes give
$|G_s\rangle=Z^{s(0,1,1)}|G_{\mathrm{base}}\rangle$ for $s\in\mathbb F_3$.
They span the CWS code
$(\Gam_{\mathrm{base}},\Cc)$ with $\Cc=\mathrm{span}\{(0,1,1)\}$.
The logical Pauli operators can be chosen as
$\overline{X}=Z_1Z_2$ and
$\overline{Z}=K_1^{-1}=X_1^2Z_0^2$, so that
$\overline{X}|G_s\rangle=|G_{s+1}\rangle$ and
$\overline{Z}|G_s\rangle=\omega^s|G_s\rangle$.

\section{The four-layer brickwall example}\label{sec:example}
We stitch $N$ copies of the base code of Sec.~\ref{sec:prelim-ame} into a ring by four brickwall layers
and prove that the resulting code has distance exactly four for every $N\ge3$.

\subsection{Code construction}\label{sec:example-graph}

\begin{figure}[t]
  \centering
  \begin{minipage}[c]{0.62\textwidth}
    \centering
    \begin{tikzpicture}[x=1.0cm,y=0.46cm,every node/.style={font=\scriptsize}]
      \foreach \xl/\xr/\lab/\xc in {0.6/1.95/1/1.3, 2.25/4.15/2/3.0,
                                    4.45/6.95/3/5.5, 7.25/8.55/4/7.9}{
        \fill[black!4,rounded corners] (\xl,-0.7) rectangle (\xr,8.7);
        \node[gray,font=\scriptsize] at (\xc,9.35){layer~\lab};
      }
      \node[gray,font=\tiny] at (7.9,8.75){$\equiv$ layer~1};
      \foreach \i in {0,...,8}{
        \draw[gray] (0.2,8-\i) -- (9.0,8-\i);
        \node[left,font=\tiny] at (0.2,8-\i){$|{+}\rangle_{\i}$};
      }
      \foreach \by in {7,4,1}{
        \draw[decorate,decoration={brace,amplitude=4pt},gray!75]
          (-0.62,\by+1.4) -- (-0.62,\by-1.4);}
      \foreach \by/\blab in {7/0,4/1,1/2}{
        \node[gray,font=\tiny,rotate=90] at (-0.95,\by){block \blab};}
      \czI{1.0}{8}{7}\czI{1.0}{5}{4}\czI{1.0}{2}{1}
      \czII{1.6}{8}{6}\czII{1.6}{5}{3}\czII{1.6}{2}{0}
      \czI{2.6}{7}{6}\czI{2.6}{4}{3}\czI{2.6}{1}{0}
      \czII{3.2}{7}{5}\czII{3.2}{4}{2}
      \czII{3.8}{1}{8}
      \czI{4.8}{6}{5}\czI{4.8}{3}{2}
      \czI{5.4}{0}{8}
      \czII{6.0}{6}{4}\czII{6.0}{3}{1}
      \czII{6.6}{0}{7}
      \czI{7.6}{5}{4}\czI{7.6}{2}{1}\czI{7.6}{8}{7}
      \czII{8.2}{5}{3}\czII{8.2}{2}{0}\czII{8.2}{8}{6}
    \end{tikzpicture}\\[0.4em]
    {\footnotesize (a) four brickwall layers ($n=9$), each the base pattern
     shifted by one site}
  \end{minipage}\hfill
  \begin{minipage}[c]{0.34\textwidth}
    \centering
    \begin{tikzpicture}[scale=1.05,every node/.style={font=\scriptsize},
      weight1/.style={blue!70,line width=.8pt},
      weight2/.style={red!70,dashed,line width=.8pt}]
      \def\N{9}
      \def\GraphNearest{2,1,1}
      \def\GraphNextNearest{1,2,2}
      \foreach \i/\bcol in {0/blue!12,1/blue!12,2/blue!12,
                            3/green!16,4/green!16,5/green!16,
                            6/orange!18,7/orange!18,8/orange!18}{
        \node[circle,draw,fill=\bcol,inner sep=1.3pt]
          (v\i) at ({90-\i*360/\N}:1.5) {\i};
      }
      \foreach \i in {0,...,8}{
        \pgfmathtruncatemacro{\j}{mod(\i+1,9)}
        \pgfmathtruncatemacro{\kk}{mod(\i+2,9)}
        \pgfmathtruncatemacro{\residue}{mod(\i,3)}
        \pgfmathtruncatemacro{\wone}{{\GraphNearest}[\residue]}
        \pgfmathtruncatemacro{\wtwo}{{\GraphNextNearest}[\residue]}
        \draw[weight\wone] (v\i) -- (v\j);
        \draw[weight\wtwo] (v\i) -- (v\kk);
      }
    \end{tikzpicture}\\[0.4em]
    {\footnotesize (b) graph $\Gam$, $n=9$}
  \end{minipage}
  \caption{The four-layer construction for $n=9$.
    (a) The circuit on $\lvert+\rangle^{\otimes9}$; blue and red gates are
    $\mathrm{CZ}_{i,i+1}$ and $\mathrm{CZ}_{i,i+2}$, and each braced block of
    three qutrits carries the base graph of the $[[3,1,2]]_3$ code at layer~1.
    (b) The resulting graph [Eq.~\eqref{eq:gamma9}], with the same vertex labels as in (a).
    Solid blue and dashed red edges represent accumulated weights $1$ and $2$
    modulo $3$, respectively; node colors mark the three base-code blocks.}
  \label{fig:construction}
\end{figure}
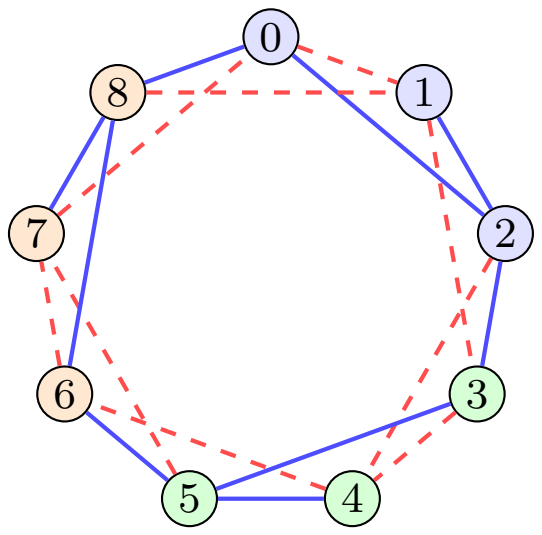

We place $N$ copies of the base code on a ring of $n=3N$ qutrits.
All sites start in $\lvert+\rangle^{\otimes n}$.
Layer~1 applies $\mathrm{CZ}$ on $(3j,3j+1)$ and $\mathrm{CZ}^2$ on $(3j,3j+2)$ for each block $j$, preparing its base graph.
Layers $2$--$4$ repeat this pattern shifted by one, two, and three sites.
We call this the \emph{four-layer brickwall construction}.
The initial state $|+\rangle^{\otimes n}$ is the graph state of the empty graph, and each $\mathrm{CZ}_{ij}^{a}$ adds $a$ to $\Gam_{ij}$ modulo $3$, so the circuit prepares the graph state $|G\rangle$ whose adjacency matrix $\Gam$ is given in Eq.~\eqref{eq:gamma}.
Figure~\ref{fig:construction} shows the circuit and graph at $n=9$.

The classical code is $\Cc=\mathrm{span}\{\cz\}$ with $\cz=(011)^N$, the base-code word $(0,1,1)$ of Sec.~\ref{sec:prelim-ame} repeated on every block, so $\wt(\cz)=2N$ and $k=1$.
The \emph{stitched code} $\mathcal Q$ is the CWS code $(\Gam,\Cc)$, with codewords $Z^{s\cz}|G\rangle$, $s\in\mathbb F_3$.
For $n=9$ ($N=3$), the adjacency of Fig.~\ref{fig:construction}(b) is
\begin{equation}\label{eq:gamma9}
  \Gam^{(9)}=\begin{pmatrix}
    0&2&1&0&0&0&0&2&1\\
    2&0&1&2&0&0&0&0&2\\
    1&1&0&1&2&0&0&0&0\\
    0&2&1&0&2&1&0&0&0\\
    0&0&2&2&0&1&2&0&0\\
    0&0&0&1&1&0&1&2&0\\
    0&0&0&0&2&1&0&2&1\\
    2&0&0&0&0&2&2&0&1\\
    1&2&0&0&0&0&1&1&0
  \end{pmatrix}\quad\text{over }\mathbb{F}_3.
\end{equation}
For every $n=3N\ge6$, each vertex $i$ has the four neighbours $i\pm1$ and $i\pm2$, with weights depending only on $i\bmod3$:
\begin{equation}\label{eq:gamma}
  \begin{array}{c|cccc}
    i\bmod3 & \Gam_{i,i-2} & \Gam_{i,i-1} & \Gam_{i,i+1} & \Gam_{i,i+2} \\
    \hline
    0 & 2 & 1 & 2 & 1 \\
    1 & 2 & 2 & 1 & 2 \\
    2 & 1 & 1 & 1 & 2
  \end{array}
\end{equation}

At $n=3$ there is a single block and nothing is stitched.
At $n=6$, Eq.~\eqref{eq:gamma} still holds, but the ring is so short that two adjacent sites and their neighbours cover it; a word with $\wt(\mathbf{a})=2$ can then cancel $\cz$ outside $\supp\mathbf{a}$, giving $d=2$.
From here on we take $N\ge3$.

\subsection{Distance four proof}\label{sec:example-distance}
\begin{theorem}[Brickwall distance]\label{thm:dist}
The code $\mathcal{Q}$ of the four-layer brickwall family has
distance $d=4$ for every $n=3N$ with $N\ge3$ (and $d=2$ for $n=3,6$).
\end{theorem}

\begin{proof}[Proof sketch]
The distance upper bound comes from an explicit logical operator.
Take $\mathbf{a}=\ev_u+\ev_{u+1}$ with $u\equiv1\pmod3$.
By Eq.~\eqref{eq:gamma}, sites $u-1$ and $u+2$ each receive weights $2$ and $1$
from the two vertex operators, which cancel in $\mathbb F_3$,
so $\prod_iK_i^{a_i}$ has support $\{u-2,u,u+1,u+3\}$ and weight four.
Since $\mathbf{a}\cdot\cz=2\ne0$, it is a logical operator, and $d\le4$ for all $N\ge2$.

Appendix~\ref{app:dproof} gives the full proof; here we sketch the lower-bound argument separately for the graph and classical sectors.

\emph{Graph part.}
For $\wt(\mathbf{a})\ge4$ the support of $\mathbf{a}$ alone suffices; for $\wt(\mathbf{a})=1$ the operator is a
power of some $K_i$, of weight $1+\deg(i)=5$ by Eq.~\eqref{eq:gamma}.
For $\wt(\mathbf{a})=2,3$ and $n\ge9$, two consecutive support sites $r<l$ have at least four sites between them (except at $n=9,12$ when $\wt(\mathbf{a})=3$).
Then $r+2$ and $l-2$ are distinct, and each receives a
single contribution: $(\mathbf{a}\Gam)_{r+2}=a_r\Gam_{r,r+2}\ne0$ and $(\mathbf{a}\Gam)_{l-2}=a_l\Gam_{l,l-2}\ne0$ by Eq.~\eqref{eq:gamma}.
These two sites lie outside $\supp\mathbf{a}$, giving weight at least $\wt(\mathbf{a})+2$.
The exceptions are closed in Appendix~\ref{app:dproof}.
Together with the weight-four operator above, this proves $m=3$, hence $\dgr\ge4$.

\emph{Classical part.}
Each support site of $\mathbf{a}$ has four neighbours, so $\mathbf{a}\Gam$ cancels at most
four coordinates of $\supp\cz$ per site.
A classical-sector word of weight at most three would therefore have
$\wts\ge2N-12>3$ for $N\ge8$, a contradiction.
A finite enumeration covers the remaining $3\le N\le7$ (Appendix~\ref{app:dproof}).
Thus $\dcl\ge4$.

By Proposition~\ref{thm:t3}, $d=\min(\dgr,\dcl)\ge4$. Combined with the distance upper bound, we therefore show $d=4$.
\end{proof}

These codes are pure because $d=m+1$, also at $n=3,6$.
Figure~\ref{fig:collapse} compares $m$ with $\lfloor n/2\rfloor$.
The pure-$X$ and pure-$Z$ logical operators of Appendix~\ref{app:xz} have weight growing with $N$, whereas the weight-four logical operator above mixes $X$ and $Z$.

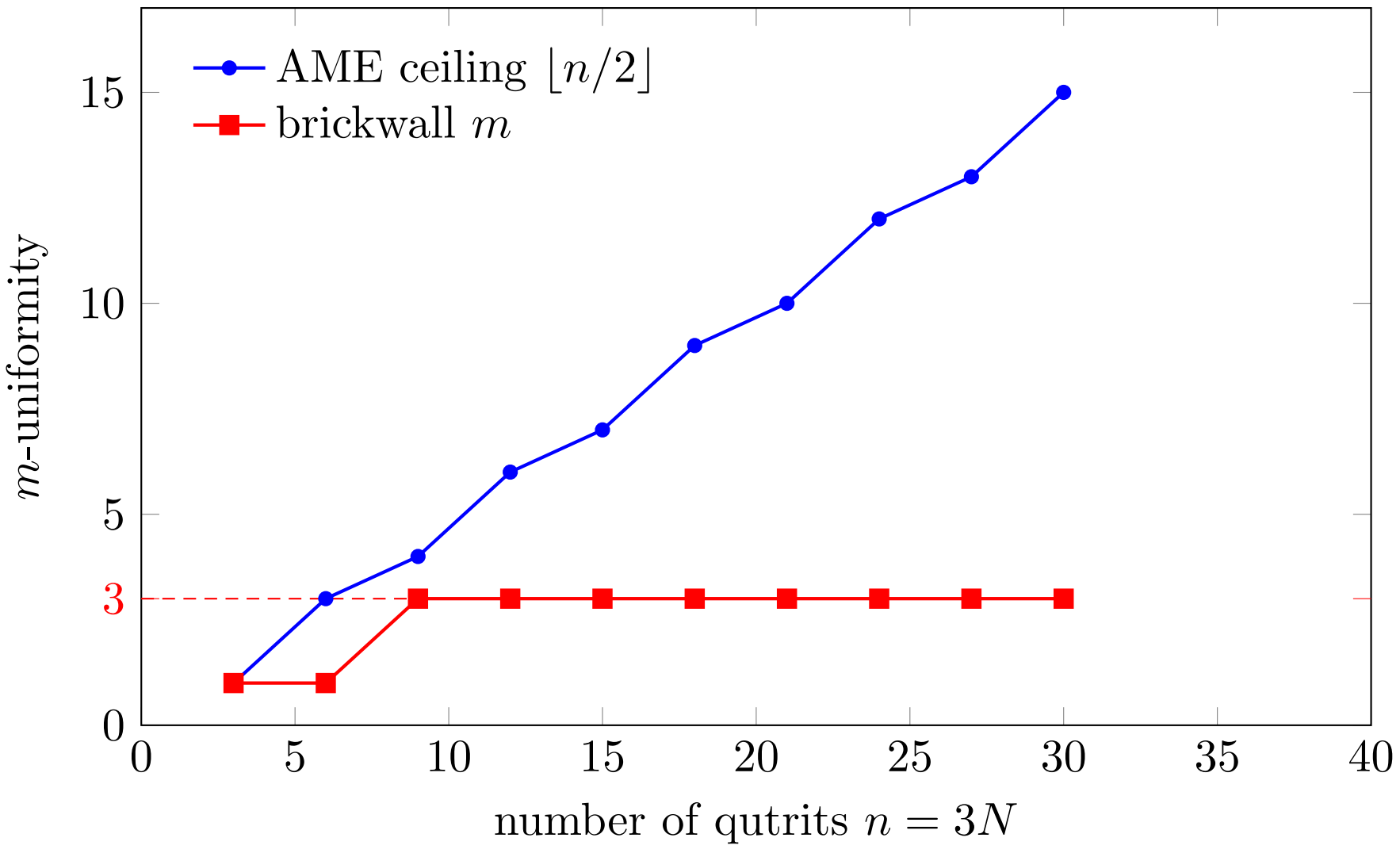
\begin{figure}[t]
  \centering
  \begin{tikzpicture}
  \begin{axis}[
    width=0.72\textwidth, height=0.46\textwidth,
    xlabel={number of qutrits $n=3N$}, ylabel={$m$-uniformity},
    xmin=0, xmax=40, ymin=0, ymax=17,
    legend pos=north west, legend cell align=left,
    legend style={font=\small,draw=none,fill=none},
    extra y ticks={3},
    extra y tick labels={\textcolor{red}{3}},
    extra y tick style={tick style={red},grid=none},
  ]
    \addplot[red,densely dashed,forget plot] coordinates {(0,3)(30,3)};
    \addplot[blue,thick,mark=*,mark size=1.4pt] coordinates {
      (3,1)(6,3)(9,4)(12,6)(15,7)(18,9)(21,10)(24,12)(27,13)(30,15)};
    \addlegendentry{AME ceiling $\lfloor n/2\rfloor$}
    \addplot[red,thick,mark=square*,mark size=2pt] coordinates {
      (3,1)(6,1)(9,3)(12,3)(15,3)(18,3)(21,3)(24,3)(27,3)(30,3)};
    \addlegendentry{brickwall $m$}
  \end{axis}
  \end{tikzpicture}
  \caption{Uniformity of the four-layer brickwall family (red) and the AME ceiling
    $\lfloor n/2\rfloor$ (blue). The brickwall has $m=1$ at $n=3,6$ and $m=3$
    for every $n=3N\ge9$, while the ceiling grows with $n$.}
  \label{fig:collapse}
\end{figure}

\section{Fixed range: a local logical observable}\label{sec:range}
Section~\ref{sec:example} determined the distance of one specific construction.
An upper bound holds in general.
Take any graph prepared from $|+\rangle^{\otimes n}$ by a circuit of weighted CZ gates and single-qudit diagonal Clifford gates, and any nonzero linear code $\Cc\subseteq\Fq^n$.
The resulting CWS graph code has $d\le2R+1$ (Theorem~\ref{cor:nogo}), where the \emph{gate range} $R$ is the largest $\dist(i,j)$ over all two-qudit gates.

As in Sec.~\ref{sec:example-graph}, each $\mathrm{CZ}_{ij}^{a}$ adds $a$ to $\Gam_{ij}$, so the CZ gates prepare a graph state with $\Gam_{ij}$ equal to the sum in $\Fq$ of the exponents of all gates on the pair $(i,j)$.
The single-qudit diagonal Clifford gates commute with the CZ gates and with every $Z^{\bc}$, so they map the code to a locally Clifford-equivalent code with the same distance, and we drop them.
No gate acts on a pair with $\dist(i,j)>R$, so $\Gam$ has bandwidth at most $R$.
Adding more layers of gates changes the edge weights but not this bound, so nothing below depends on the circuit depth.
Conversely, any graph of bandwidth at most $R$ is prepared by CZ gates of range at most $R$; from here on we therefore state results for graphs of bandwidth at most $R$.

\subsection{Locality limit}\label{sec:locality}

\begin{lemma}[Bandwidth bound]\label{lem:mub}
Let $m$ be the uniformity of the graph state $|G\rangle$.
Then $m\le\min_i\deg(i)$. If $\Gam$ has bandwidth at most $R$, then
\begin{equation}\label{eq:mub}
 m\le\min_i\deg(i)\le2R.
\end{equation}
\end{lemma}
\begin{proof}
By Eq.~\eqref{eq:muniform}, $m+1$ is at most the weight of any nonzero stabilizer.
Each vertex operator $K_i$ has label $[\ev_i\mid\ev_i\Gam]$ and hence weight $1+\deg(i)$.
If $\Gam$ has bandwidth at most $R$, each vertex has at most $2R$ neighbours.
\end{proof}

\begin{theorem}[Locality limit]\label{cor:nogo}
Let $(\Gam,\Cc)$ be a CWS graph code with $\Cc\ne\{0\}$ and minimum distance $d$.
Write $\supp\Cc=\bigcup_{\bc\in\Cc}\supp\bc$.
For every $i\in\supp\Cc$, the vertex operator $K_i$ is a logical operator of weight $1+\deg(i)$.
Hence $d\le1+\min_{i\in\supp\Cc}\deg(i)$, and $d\le2R+1$ if $\Gam$ has bandwidth at most $R$.
\end{theorem}
\begin{proof}
For $i\in\supp\Cc$, choose $\bc\in\Cc$ with $c_i\ne0$.
Then $\ev_i\notin\Cc^\perp$ and $K_i$ belongs to the graph sector.
Its action is $K_iZ^{\bc}|G\rangle=\omega^{-c_i}Z^{\bc}|G\rangle$.
Its support is vertex $i$ and its neighbours, giving the bounds.
\end{proof}
For qubit CWS codes, Kovalev et al.\ obtained the bound $d\le 1+\deg(i)$
for every $i\in\supp\Cc$~\cite[Lemma~3]{KovalevDumerPryadko2011}.
For each such $i$, measuring $K_i$ on its support of at most $2R+1$ sites reveals logical information,
so erasing those sites cannot be corrected.
The bound $d\le 2R+1$ parallels the one-dimensional constant-distance bound of Bravyi and
Terhal~\cite{bravyiterhal2009}; the graph description gives the specific operator.

\subsection{Controlling the classical sector}\label{sec:t3}
Theorem~\ref{cor:nogo} bounds the distance through the graph sector, $d\le\dgr\le2R+1$.
By Proposition~\ref{thm:t3}, $d=\min(\dgr,\dcl)$, so the classical sector can lower the distance further.
This subsection bounds $\dcl$ by the minimum distance of $\Cc$.
For $\Cc\ne\{0\}$, write $d_{\min}(\Cc)$ for the minimum Hamming weight in $\Cc\setminus0$.
\begin{proposition}[Classical-sector bounds]\label{prop:dclass}
For a graph of bandwidth at most $R$,
\begin{equation}\label{eq:classical-sandwich}
 \left\lceil\frac{d_{\min}(\Cc)}{2R+1}\right\rceil\le\dcl\le d_{\min}(\Cc).
\end{equation}
\end{proposition}
\begin{proof}
By Eq.~\eqref{eq:sectors}, taking $\mathbf{a}=0$ proves the upper bound.
For the lower bound, set $\bzz=\mathbf{a}\Gam+\bc$.
Write $N_R(\mathbf{a})=\bigcup_{i\in\supp\mathbf{a}}\{j:\dist(i,j)\le R\}$ for the sites within cyclic distance $R$ of $\supp\mathbf{a}$.
The identity $\bc=\bzz-\mathbf{a}\Gam$ implies
$\supp\bc\subseteq\supp\bzz\cup\supp(\mathbf{a}\Gam)\subseteq\supp\bzz\cup N_R(\mathbf{a})$.
Let $w=|\supp\mathbf{a}\cup\supp\bzz|$; then
$|\supp\bzz\cup N_R(\mathbf{a})|\le w+|N_R(\mathbf{a})\setminus\supp\mathbf{a}|\le w+2R\,\wt(\mathbf{a})\le(2R+1)w$;
hence $d_{\min}(\Cc)\le\wt(\bc)\le(2R+1)w$ for every $\mathbf{a}$ and nonzero $\bc$,
so $d_{\min}(\Cc)\le(2R+1)\dcl$.
\end{proof}
Thus, for an integer $t\ge1$, $\dcl\ge t$ holds whenever $d_{\min}(\Cc)>(2R+1)(t-1)$.
Otherwise, checking every $\mathbf{a}$ with $\wt(\mathbf{a})\le t-1$ against every nonzero $\bc\in\Cc$
decides whether $\dcl\ge t$, since any classical-sector element of weight below $t$ has $\wt(\mathbf{a})\le t-1$.

\section{Fixed period: the logical free distance}\label{sec:band}
Section~\ref{sec:range} allows any graph of bandwidth at most $R$ and any nonzero classical code, and therefore gives only the upper bound $d\le2R+1$, not the value of the distance.
This section restricts to a $p$-periodic graph and a one-dimensional classical code $\Cc=\mathrm{span}\{\bc\}$ whose generator $\bc$ repeats a fixed block of length $p$, as in the brickwall construction.
Under this restriction the distance stops changing once the number of blocks is large enough, and we determine this eventual distance exactly: it equals the least weight of a finite-support logical operator on the infinite line.

\subsection{Bands and logical free distance}\label{sec:band-def}
The graph of the brickwall construction (Sec.~\ref{sec:example}) is determined by Eq.~\eqref{eq:gamma}.
Continuing these weights along all integers gives an infinite periodic adjacency matrix.
For a periodic circuit in the setting of Sec.~\ref{sec:range}, the accumulated weights, continued along all integers, also define an infinite periodic adjacency matrix.

\begin{figure}[htbp]
  \centering
  \begin{tikzpicture}[
    every node/.style={font=\small},
    panel/.style={inner sep=0pt,minimum height=3.6cm},
    vertex/.style={circle,draw=black!65,minimum size=4.5mm,inner sep=0pt,font=\scriptsize},
    weight1/.style={blue!70,line width=.8pt},
    weight2/.style={red!70,dashed,line width=.8pt},
    maparrow/.style={->,line width=.7pt,black!70}
  ]
    \def\BandNearest{2,1,1}
    \def\BandNextNearest{1,2,2}
    \node[panel,minimum width=3.8cm] (ringpanel) {};
    \node[panel,minimum width=7.6cm,right=2.2cm of ringpanel] (linepanel) {};

    \begin{scope}[shift={(ringpanel.center)}]
      \node at (0,2.03) {(a) Ring graph $\Gam^{(9)}$};
      \foreach \i in {0,...,8}
        \coordinate (v\i) at ({90-40*\i}:1.48);
      \foreach \i in {0,...,8}{
        \pgfmathtruncatemacro{\j}{mod(\i+1,9)}
        \pgfmathtruncatemacro{\k}{mod(\i+2,9)}
        \pgfmathtruncatemacro{\residue}{mod(\i,3)}
        \pgfmathtruncatemacro{\wone}{{\BandNearest}[\residue]}
        \pgfmathtruncatemacro{\wtwo}{{\BandNextNearest}[\residue]}
        \draw[weight\wone] (v\i)--(v\j);
        \draw[weight\wtwo] (v\i)--(v\k);
      }
      \foreach \i/\bcol in {0/blue!12,1/blue!12,2/blue!12,
        3/green!16,4/green!16,5/green!16,6/orange!18,7/orange!18,8/orange!18}{
        \node[vertex,fill=\bcol] at (v\i) {\i};
      }
    \end{scope}

    \begin{scope}[shift={(linepanel.center)}]
      \node at (0,2.03) {(b) Infinite periodic extension $\Ginf$};
      \fill[black!2] (-2.475,-.94) rectangle (2.475,.90);
      \foreach \i in {-2,...,10}
        \coordinate (u\i) at ({.55*(\i-4)},0);
      \node at (-3.7,0) {$\cdots$};
      \node at (3.7,0) {$\cdots$};
      \foreach \i in {-2,...,9}{
        \pgfmathtruncatemacro{\j}{\i+1}
        \pgfmathtruncatemacro{\residue}{mod(\i+3,3)}
        \pgfmathtruncatemacro{\wone}{{\BandNearest}[\residue]}
        \draw[weight\wone] (u\i)
          .. controls +(0,.66) and +(0,.66) .. (u\j);
      }
      \foreach \i in {-2,...,8}{
        \pgfmathtruncatemacro{\j}{\i+2}
        \pgfmathtruncatemacro{\residue}{mod(\i+3,3)}
        \pgfmathtruncatemacro{\wtwo}{{\BandNextNearest}[\residue]}
        \draw[weight\wtwo] (u\i)
          .. controls +(0,-.96) and +(0,-.96) .. (u\j);
      }
      \foreach \i in {-2,...,10}{
        \pgfmathtruncatemacro{\folded}{mod(\i+9,9)}
        \ifnum\folded<3 \def\bcol{blue!12}\else
          \ifnum\folded<6 \def\bcol{green!16}\else\def\bcol{orange!18}\fi\fi
        \node[vertex,fill=\bcol,minimum size=4.0mm] at (u\i) {\i};
      }
      \foreach \xx in {-2.475,2.475}
        \draw[black!40,densely dashed] (\xx,-.94)--(\xx,.90);
      \draw[decorate,decoration={brace,amplitude=3pt},black!65]
        (-2.20,1.08)--(-1.10,1.08) node[midway,above=3pt] {$R=2$};
      \foreach \cellleft/\cellright in {-2.40/-.90,-.75/.75,.90/2.40}{
        \draw[decorate,decoration={brace,mirror,amplitude=3pt},black!65]
          (\cellleft,-1.10)--(\cellright,-1.10) node[midway,below=3pt] {$p=3$};
      }
      \node[font=\scriptsize,align=center,black!65] at (-3.1,-1.30)
        {$-2\mapsto7$\\$-1\mapsto8$};
      \node[font=\scriptsize,align=center,black!65] at (3.1,-1.30)
        {$9\mapsto0$\\$10\mapsto1$};
    \end{scope}

    \draw[maparrow] ($(ringpanel.east)+(0,.45)$)--($(linepanel.west)+(0,.45)$)
      node[midway,above=3pt,align=center,font=\scriptsize] {extend the\\periodic rule};
    \draw[maparrow] ($(linepanel.west)+(0,-.45)$)--($(ringpanel.east)+(0,-.45)$)
      node[midway,below=3pt,align=center,font=\scriptsize] {fold modulo $9$};
  \end{tikzpicture}
  \caption{The $n=9$ brickwall graph and its infinite periodic extension.
    (a) The vertex numbering and block colors are those of Fig.~\ref{fig:construction}(b).
    (b) Repeating the edge weights in Eq.~\eqref{eq:gamma} gives a band with $p=3$ and $R=2$.
    In both subfigures, solid blue and dashed red denote weights $1$ and $2$ in $\mathbb F_3$,
    the accumulated CZ exponents modulo $3$.
    Upper and lower arcs in (b) join sites one and two steps apart.
    The shading selects sites $0,\ldots,8$ as representatives for folding modulo $9$;
    the arrows below the exterior sites show their images on the ring.
    For example, the line edge $(7,9)$ folds to the ring edge $(7,0)$ with weight $2$.}
  \label{fig:ladder}
\end{figure}
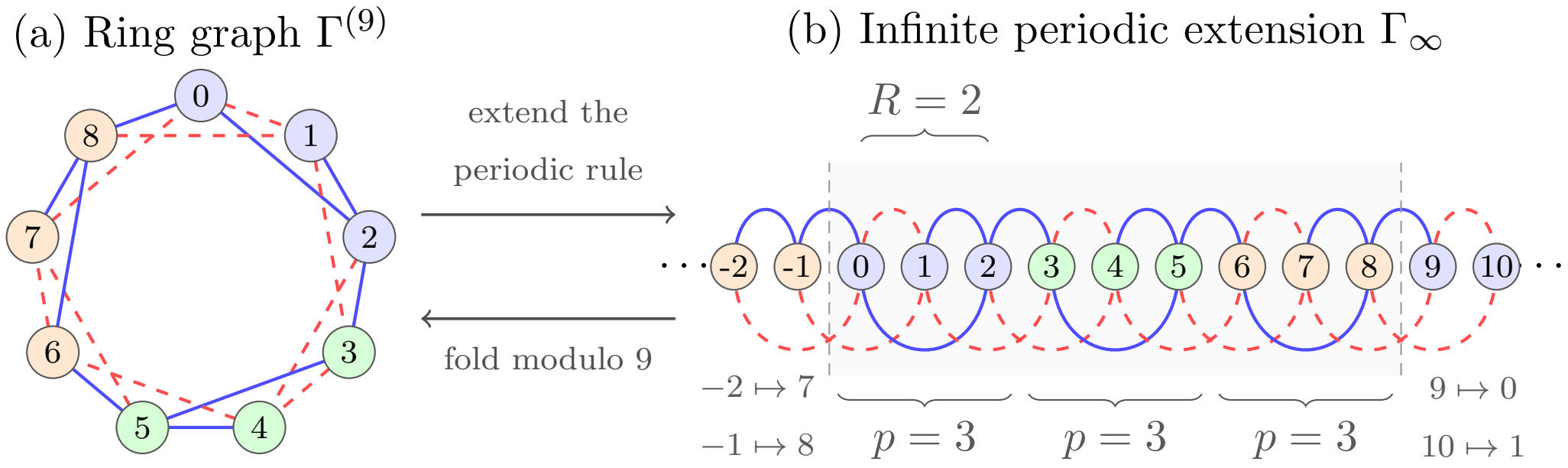

\begin{definition}[Band]\label{def:band}
A \emph{band} $\Band=(q,p,R;\Ginf)$ is a $p$-periodic graph on $\mathbb Z$ over $\Fq$ with bandwidth at most $R$, for integers $p,R\ge1$.
For every integer $N\ge1$ with $n=pN>2R$, its \emph{ring realization} is the graph on $\mathbb Z_n$ obtained by folding modulo $n$, $(\Gam_n)_{ij}=\sum_{k\in\mathbb Z}(\Ginf)_{i,j+kn}$, $0\le i,j<n$; this sum and all later sums of entries are taken in $\Fq$.
\end{definition}
Figure~\ref{fig:ladder} illustrates this correspondence for the $n=9$ graph of Fig.~\ref{fig:construction}(b).
Conversely, take a $p$-periodic graph on $\mathbb Z_n$ of bandwidth at most $R$, with $n=pN>2R$.
Its \emph{line extension} is determined by the forward edge weights:
\begin{equation}\label{eq:band-extension}
 (\Ginf)_{i,i+r}=(\Gam_n)_{i\bmod n,\,(i+r)\bmod n},\qquad 1\le r\le R.
\end{equation}
Symmetry determines the negative offsets; the diagonal and entries beyond distance $R$ are zero.
The condition $n>2R$ ensures that folding this extension returns $\Gam_n$.

The \emph{fold} map $\pi_n$ sums the coordinates that have the same index modulo $n$: $(\pi_n\mathbf{a})_j=\sum_k a_{j+kn}$.
Periodicity implies $\pi_n(\mathbf{a}\Ginf)=(\pi_n\mathbf{a})\Gam_n$ for every finite-support $\mathbf{a}$.
Such a folding is also called \emph{tail-biting} in
convolutional coding~\cite{mawolf1986,forneygrasslguha2007}.

A \emph{line word} is $[\mathbf{a}\mid\mathbf{a}\Ginf]$ with $\mathbf{a}$ of finite support; by analogy with convolutional codes~\cite{lincostello2004}, the \emph{free distance} is the minimum weight of a nonzero line word:
\begin{equation}\label{eq:dfreedef}
 \dfree=\min_{\substack{\mathbf{a}\ne0\\\text{finite support}}}
 \wts([\mathbf{a}\mid\mathbf{a}\Ginf]).
\end{equation}
We now turn to the classical code.
Fix a nonzero $\mu\in\Fq^p$.
Repeating $\mu$ $N$ times gives $\bc_N=\mu^N=(\mu,\dots,\mu)\in\Fq^{pN}$, and the classical code is $\Cc_N=\mathrm{span}\{\bc_N\}$.
The \emph{logical character} $\chi_\mu(\mathbf{a})=\sum_{i\in\mathbb Z}a_i\mu_{i\bmod p}$
is the line version of $\mathbf{a}\cdot\bc_N$ (Sec.~\ref{sec:prelim-cws}); it is preserved by folding because $p\mid n$.
Define the \emph{logical free distance} by
\begin{equation}\label{eq:logical-free}
 d^{\log}_{\mathrm{free}}(\Band,\mu)=
 \min_{\substack{\chi_\mu(\mathbf{a})\ne0\\\text{finite support}}}
 \wts([\mathbf{a}\mid\mathbf{a}\Ginf]).
\end{equation}
Words with $\chi_\mu=0$ act trivially on the code. Therefore they are excluded even if they are the lightest.

\subsection{Eventual code distance}\label{sec:t2}
Write $d^{\log}=d^{\log}_{\mathrm{free}}(\Band,\mu)$.
Let $\ell$ be the length of the shortest interval that contains the support of some
word attaining $d^{\log}$.
Set $n_0=\max\{\ell,2R d^{\log},2R+1\}$ and $H_R=4R^2+2R+1$.
\begin{theorem}[Logical free distance]\label{thm:logical-free}
Let $\Band=(q,p,R;\Ginf)$ be a band and $\mu\in\Fq^p$ nonzero.
Let $\mathcal Q_N$ be the CWS code $(\Gam_{pN},\Cc_N)$.
\renewcommand{\labelenumi}{(\roman{enumi})}
\begin{enumerate}
\item $\dfree\le d^{\log}\le2R+1$.
\item $\dgr=d^{\log}$ for every $pN\ge n_0$, and $n_0\le H_R$.
\item If also $N\wt(\mu)>(2R+1)(d^{\log}-1)$, then $d=d^{\log}$.
\item If $N\wt(\mu)>(2R+1)(d^{\log}-1)$ and $pN\ge H_R$, the code is degenerate
if and only if $\dfree<d^{\log}$.
\end{enumerate}
\end{theorem}
We prove the first claim of (ii) here; Appendix~\ref{app:logical-free} proves the rest.
\begin{proof}[Proof of (ii)]
Take a line word attaining $d^{\log}$ whose support lies in an interval of length $\ell$, and fold it.
For $n\ge\ell$, no two support sites coincide modulo $n$, so the weight is preserved.
The logical character $\chi_\mu$ is also unchanged, so the fold is a graph-sector logical operator of weight $d^{\log}$; hence $\dgr\le d^{\log}$.

Conversely, suppose a graph-sector logical operator $[\mathbf{a}\mid\mathbf{a}\Gam_n]$ of the ring has weight $w<d^{\log}$.
If every \emph{gap}, a maximal set of consecutive sites outside $\supp\mathbf{a}$, has fewer
than $2R$ sites, then
$n\le2R\wt(\mathbf{a})\le2Rw<2R d^{\log}$, contradicting $n=pN\ge n_0$.
Cut inside a gap of at least $2R$ sites, leaving at least $R$ of them at each boundary.
Place $\mathbf{a}$ on that interval of the line; the gap sites left at each boundary, at least $R$ of them, keep $\supp(\mathbf{a}\Ginf)$ inside the interval.
Folding the interval back onto the ring returns the original word without overlap, so the line word has the same weight $w<d^{\log}$ and the same nonzero $\chi_\mu$.
This contradicts the definition of $d^{\log}$.
\end{proof}

Let $\ell_f$ be the length of the shortest interval that contains the support of some word attaining $\dfree$.
\begin{corollary}[Free-distance constancy]\label{thm:t2}
Let $\Band$ be a band and let $n=pN\ge\max\{\ell_f,2R\dfree,\allowbreak 2R+1\}$. Then we have
\begin{equation}\label{eq:saturation}
 \min_{\mathbf{a}\ne0}\wts([\mathbf{a}\mid\mathbf{a}\Gam_n])=\dfree.
\end{equation}
Consequently the graph state of $\Gam_n$ has uniformity $m=\dfree-1$. Moreover $\ell_f\le H_R$.
\end{corollary}
\begin{proof}
The proof of (ii) without the constraint $\chi_\mu\ne0$ gives the first equality, and Eq.~\eqref{eq:muniform} gives $m=\dfree-1$.
Appendix~\ref{app:logical-free} proves $\ell_f\le H_R$.
\end{proof}

\subsection{The brickwall revisited}\label{sec:band-example}
For the four-layer brickwall construction with $p=3$, $R=2$, and $\mu=(0,1,1)$,
the weight-four word from Sec.~\ref{sec:example-distance} has $\chi_\mu=2\ne0$.
The graph-part argument of Sec.~\ref{sec:example-distance} also holds on the line: the sites two steps beyond the last and before the first site of $\supp\mathbf{a}$ each receive a single nonzero contribution, giving
$\dfree=d^{\log}=4$, $\ell=6$, and $n_0=16$.
The classical condition in Theorem~\ref{thm:logical-free}(iii) is $2N>15$, or $N\ge8$.
The direct proof of Theorem~\ref{thm:dist} covers the remaining $3\le N\le7$.
All these codes are pure because $d=m+1$.

\section{Discussion and outlook}\label{sec:discussion}
In the diagonal AME-stitching setting, fixed gate range prevents distance growth.
For every $i\in\supp\Cc$, the vertex operator $K_i$ is a logical operator of weight at most $2R+1$, and a fixed periodic rule has
distance equal to its logical free distance once the condition of Theorem~\ref{thm:logical-free}(iii) holds.

When we do not constrain the gate range to be constant, the distance can grow with $n$.
An example code family can be constructed by dividing a ring of $n=(2R+1)^2$ qutrits into $2R+1$ blocks, and for each block joining its centre to the other $2R$ qutrits by $\mathrm{CZ}$ gates (Appendix~\ref{app:shor}).
The resulting code has gate range $R$ and $d=2R+1=\sqrt n$, and is locally Clifford equivalent to a generalization of Shor's code~\cite{shor1995}.

Several directions remain for future work; here we mention two of them.
First, it would be interesting to study how large the distance of a pure code can be at given gate range $R$ and local dimension $q$, since the generalized Shor code that attains $d=2R+1$ is degenerate.
Second, one could study how fast the code distance can grow with circuit depth at fixed $R$ if non-diagonal gates are used for stitching, since operator supports can then grow with depth~\cite{RaoEtAl2026}, unlike in the diagonal case.

\paragraph*{Code availability.}
Reproducibility scripts are available in the
\href{https://github.com/yinzi-xiao/gate-range-ame-stitching}{project repository}.

\paragraph*{Use of AI tools.}
We used generative AI tools (Claude, Anthropic; GPT, OpenAI) to edit the text, write code, discuss ideas, and develop and check proofs.
The authors directed the research and take full responsibility for the content of this paper.

\begin{acknowledgments}
This work was funded by the Ministry of Culture and Science of the State of North
Rhine-Westphalia and by the German Federal Ministry of Research, Technology and Space
(BMFTR) within the PhoQuant project (Grant No.\ 13N16103).
Z.R.\ acknowledges support from the German Federal Ministry of Research, Technology and
Space (BMFTR) through the Quantum Futur project ``Quantum Secure Communication with
Adaptive Layers and Ranks (Q-SCALAR)'', Grant No.\ 01N125153.
\end{acknowledgments}

\bibliography{refs}

\appendix
\setcounter{theorem}{0}
\renewcommand{\thetheorem}{\thesection.\arabic{theorem}}
\section{The CWS distance formula over \texorpdfstring{$\Fq$}{Fq}}\label{app:criterion}
\begin{lemma}\label{lem:normalizer}
The space $\Wc=\VS+\Cp$ is the normalizer of $\VQ$. Hence, for $\Cc\ne\{0\}$, Eq.~\eqref{eq:cwsdist} gives the distance of the CWS graph code over $\Fq$.
\end{lemma}
\begin{proof}
For $w=[\mathbf{a}\mid\mathbf{a}\Gam+\bc]\in\Wc$ and $s=[\mathbf{a}'\mid\mathbf{a}'\Gam]\in\VS$, the symplectic product is
\begin{equation}
 \mathbf{a}\cdot(\mathbf{a}'\Gam)-(\mathbf{a}\Gam+\bc)\cdot\mathbf{a}'=-\bc\cdot\mathbf{a}',
\end{equation}
using $\Gam=\Gam^{\mathsf T}$.
It vanishes for every $\bc\in\Cc$ exactly when $\mathbf{a}'\in\Cc^\perp$, so $\Wc$ commutes with $\VQ$.
Since $[\mathbf{a}\mid\mathbf{a}\Gam]=[\bz\mid\bc]$ forces $\mathbf{a}=0$ and $\bc=0$, $\dim\Wc=n+k$, and the normalizer of $\VQ$ has dimension $2n-\dim\Cc^\perp=n+k$; therefore $\Wc$ is the normalizer of $\VQ$, and Eq.~\eqref{eq:cwsdist} is the standard stabilizer-code distance~\cite{gottesman1997,nielsenchuang2010,ketkar2006}.
\end{proof}

\section{Proof of Theorem~\ref{thm:dist} (\texorpdfstring{$d=4$}{d=4})}\label{app:dproof}
\begin{proof}
Throughout the proof, a \emph{gap} is a maximal set of consecutive sites outside $\supp\mathbf{a}$.

\emph{Graph part.}
Let $n\ge9$, $\bc=0$ and $\mathbf{a}\ne0$.
For $\wt(\mathbf{a})\ge4$ the support of $\mathbf{a}$ alone gives $\wts\ge4$; for $\wt(\mathbf{a})=1$ the operator is a power of some $K_i$, of weight $1+\deg(i)=5$ by Eq.~\eqref{eq:gamma}.
For $\wt(\mathbf{a})\in\{2,3\}$, there are at most $\wt(\mathbf{a})$ gaps of total length $n-\wt(\mathbf{a})$, so the longest has length at least $\lceil(n-\wt(\mathbf{a}))/\wt(\mathbf{a})\rceil$.

Suppose some gap has length $g\ge4$, with $r$ the last support site before it and $l=r+g+1$ the first after it.
By Eq.~\eqref{eq:gamma}, only $r,r+1,r+3,r+4$ can contribute to coordinate $r+2$, and $r+1,r+3,r+4$ lie in this gap, so $(\mathbf{a}\Gam)_{r+2}=a_r\Gam_{r,r+2}\ne0$.
Symmetrically $(\mathbf{a}\Gam)_{l-2}=a_l\Gam_{l,l-2}\ne0$.
Both $r+2$ and $l-2$ lie in the gap and are distinct because $g\ge4$, so $\wts\ge\wt(\mathbf{a})+2\ge4$.
Such a gap exists for all $n\ge9$ when $\wt(\mathbf{a})=2$, and for all $n\ge15$ when $\wt(\mathbf{a})=3$.

The remaining case, $\wt(\mathbf{a})=3$ with all gaps of length at most $3$, occurs only at $n=9,12$.
(a) Suppose some support site $r$ has a gap of length at least $3$ on one side and at least $1$ on the other; without loss of generality $r+1,r+2,r+3$ and $r-1$ lie outside $\supp\mathbf{a}$.
Then only $r$ contributes to coordinate $r+1$, so $(\mathbf{a}\Gam)_{r+1}=a_r\Gam_{r,r+1}\ne0$; this adds a fourth site, so $\wts\ge4$.
At $n=12$ the gap lengths are $(3,3,3)$ and (a) applies; at $n=9$ it covers every gap pattern except $(2,2,2)$, that is, $\supp\mathbf{a}=\{s,s+3,s+6\}$.
(b) For $\mathbf{a}=\alpha\ev_s+\beta\ev_{s+3}+\gamma\ev_{s+6}$ at $n=9$ with $s=0$, Eq.~\eqref{eq:gamma} gives $(\mathbf{a}\Gam)_2=\alpha+\beta$, $(\mathbf{a}\Gam)_5=\beta+\gamma$, $(\mathbf{a}\Gam)_8=\gamma+\alpha$.
In $\mathbb F_3$, these vanish together only for $\alpha=\beta=\gamma=0$; hence some off-support coordinate is nonzero and $\wts\ge4$.
For $s=1$ and $s=2$, coordinates $3,6,0$ give $2(\alpha+\beta),2(\beta+\gamma),2(\gamma+\alpha)$ and $\alpha+\beta,\beta+\gamma,\gamma+\alpha$, respectively, with the same conclusion.
Every nonzero $[\mathbf{a}\mid\mathbf{a}\Gam]$ thus has $\wts\ge4$, so $m\ge3$ by Eq.~\eqref{eq:muniform} and $\dgr\ge4$.

\emph{Classical part.}
Since $\dim\Cc=1$, every nonzero $\bc$ is $\cz$ or $2\cz$, both supported on $J=\{i:i\not\equiv0\pmod3\}$ with $|J|=2N$.
A coordinate of $J$ is cancelled in $\mathbf{a}\Gam+\bc$ only if it lies in $\supp(\mathbf{a}\Gam)$, and each support site of $\mathbf{a}$ has four neighbours, so $|\supp(\mathbf{a}\Gam)|\le4\wt(\mathbf{a})$ and $\wt(\mathbf{a}\Gam+\bc)\ge2N-4\wt(\mathbf{a})$.
A classical-sector word with $\wts\le3$ has $\wt(\mathbf{a})\le3$, hence $\wts\ge\wt(\mathbf{a}\Gam+\bc)\ge2N-12>3$ for $N\ge8$, a contradiction.
For $3\le N\le7$, enumerating every $\mathbf{a}$ with $\wt(\mathbf{a})\le3$ against $\bc\in\{\cz,2\cz\}$ finds no word of weight below $4$.
Thus $\dcl\ge4$, and $d\ge4$ for all $N\ge3$ by Proposition~\ref{thm:t3}.

\emph{Upper bound.}
Take $\mathbf{a}=\ev_u+\ev_{u+1}$ with $u\equiv1\pmod3$.
By Eq.~\eqref{eq:gamma}, the coordinates $u-1$ and $u+2$ of $\mathbf{a}\Gam$ cancel ($2+1\equiv0$), leaving support $\{u-2,u,u+1,u+3\}$ and $\wts=4$.
This operator has $\bc=0$, so $m=3$; since $\mathbf{a}\cdot\cz=2\ne0$ it is logical, so $d\le4$ for all $N\ge2$.
Hence $d=4$ for every $n=3N$ with $N\ge3$.

\emph{The cases $n=3,6$.}
A weight-two logical operator exists: $[\bz\mid\cz]$ at $n=3$, and $\mathbf{a}=\ev_4+\ev_5$ with $\bc=\cz$ at $n=6$, where $\mathbf{a}\Gam+\cz$ is supported on $\{4,5\}$.
Both have $\bc\ne0$, so $d\le2$.
An exhaustive check finds no weight-one element of $\Wc\setminus\VQ$, so $d=2$, completing Theorem~\ref{thm:dist}.
\end{proof}

\begin{figure}[t]
  \centering
  \begin{tikzpicture}
  \begin{axis}[
    width=0.46\textwidth, height=0.28\textwidth,
    xlabel={number of layers $L$}, ylabel={$m$-uniformity},
    xmin=1.8,xmax=6.2,ymin=0,ymax=3.5,
    xtick={2,3,4,5,6}, ytick={0,1,2,3},
    axis line style={draw=black!45},
  ]
    \addplot[red,thick,mark=square*,mark size=2pt] coordinates {
      (2,2)(3,2)(4,3)(5,3)(6,2)};
  \end{axis}
  \end{tikzpicture}
  \caption{Layer scan at $n=9$ for the shifted brickwall pattern.
    The accumulated weights change with $L$ while the bandwidth remains at most $2$.}
  \label{fig:depth-scan}
\end{figure}
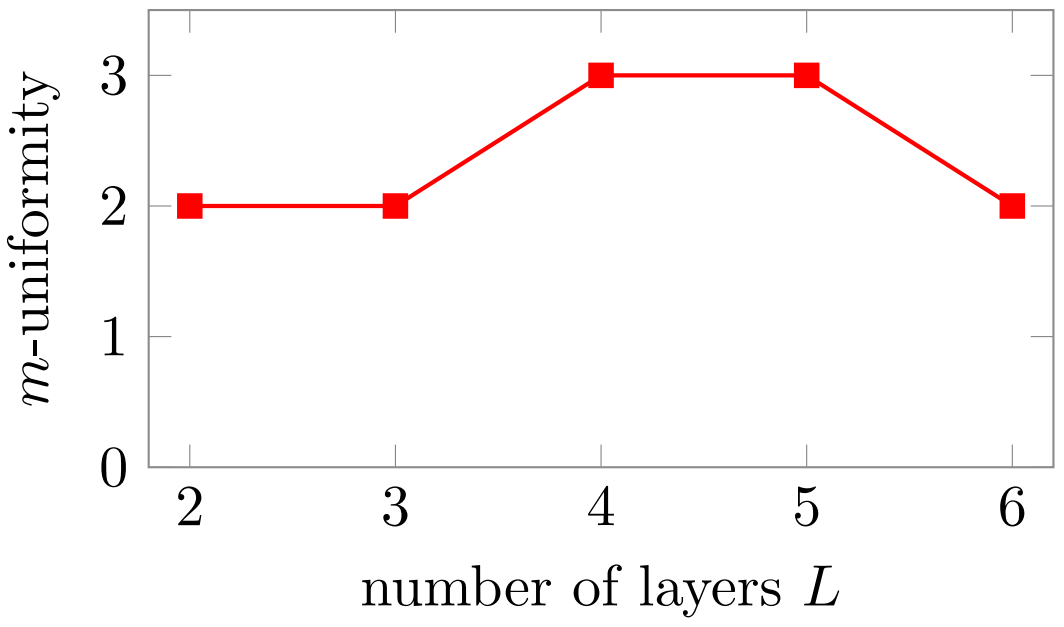

\paragraph*{Numerical checks.}\label{sec:example-checks}
At $n=12$, direct minimum-weight logical search, the graph-state distance $m+1$,
and Eq.~\eqref{eq:cwsdist} all give $d=4$.
The same enumeration with $\bc=0,\cz,2\cz$ confirms
$m=3$ and $d=4$ for $9\le n\le30$ in multiples of three, and $m=1$ at $n=3,6$.
At fixed $n=9$, changing the number of shifted layers changes the accumulated weights
and can lower $m$, as shown in Fig.~\ref{fig:depth-scan}.

\section{Pure-\texorpdfstring{$X$}{X} logicals in the two sectors}\label{app:xz}
We consider the brickwall code of Sec.~\ref{sec:example}, with $\Gam$ from Eq.~\eqref{eq:gamma} and $\Cc=\mathrm{span}\{\cz\}$.
A pure-$Z$ logical $[\bz\mid\bc]$ with $\bc\in\Cc\setminus0$ always exists, of weight
$\wt(\cz)=2N$.
A pure-$X$ logical $[\mathbf{a}\mid\bz]$ in the classical sector requires
$\mathbf{a}\Gam\in\Cc\setminus0$; such an $\mathbf{a}$ exists exactly when $\cz\in\mathrm{rowspace}(\Gam)$.
The graph sector has a separate possibility: $\mathbf{a}\Gam=0$ with $\mathbf{a}\cdot\cz\ne0$.
\begin{proposition}[X/Z asymmetry]\label{thm:xz}
For the brickwall code on $N$ blocks, a pure-$X$ logical in the classical sector exists if and only if $3\mid N$.
A pure-$X$ logical in the graph sector exists if and only if $3\nmid N$.
Consequently a pure-$X$ logical exists for every $N$.
\end{proposition}
\begin{proof}
Group the qutrits into $N$ blocks of $3$.
By $3$-periodicity, the $3\times3$ block of $\Gam$ in position $(j,j')$ depends only on $j'-j\bmod N$.
By Eq.~\eqref{eq:gamma}, only adjacent blocks interact, so
$\Gam=\sum_j(E_{jj}\otimes B_0+E_{j,j+1}\otimes B_1+E_{j,j-1}\otimes B_1^{\mathsf T})$
(indices mod $N$, $E_{jk}$ the $N\times N$ matrix unit), with blocks read off Eq.~\eqref{eq:gamma},
\begin{equation}\label{eq:blocks}
  B_0=\bigl(\begin{smallmatrix}0&2&1\\2&0&1\\1&1&0\end{smallmatrix}\bigr),\qquad
  B_1=\bigl(\begin{smallmatrix}0&0&0\\2&0&0\\1&2&0\end{smallmatrix}\bigr).
\end{equation}
\emph{Classical sector.}
For necessity, note that on vectors $[w,\dots,w]$ with equal blocks, $\Gam$ acts as
$M=B_0+B_1+B_1^{\mathsf T}=\bigl(\begin{smallmatrix}0&1&2\\1&0&0\\2&0&0\end{smallmatrix}\bigr)$,
whose kernel is spanned by $w=(0,1,1)$.
Since $\cz=[w,\dots,w]$, we get $\cz\Gam=[wM,\dots,wM]=0$, so $\cz\in\ker\Gam$ for every $N$.
As $\Gam$ is symmetric, $\mathrm{rowspace}(\Gam)=\ker(\Gam)^\perp$; hence $\cz\in\mathrm{rowspace}(\Gam)$ forces $\cz\cdot\cz=2N\equiv0\pmod3$, that is, $3\mid N$.
For sufficiency, let $3\mid N$ and let the blocks $\mathbf{a}^{(j)}$, $j=0,\dots,N-1$, of $\mathbf{a}$ repeat $(2,1,1),(1,0,0),(0,0,0)$ with period $3$.
Then $(\mathbf{a}\Gam)^{(j)}=\mathbf{a}^{(j)}B_0+\mathbf{a}^{(j-1)}B_1+\mathbf{a}^{(j+1)}B_1^{\mathsf T}$ depends only on $j\bmod3$, and each of the three block equations gives $(0,1,1)$.
So $\mathbf{a}\Gam=\cz$, and $[\mathbf{a}\mid\bz]$ is a pure-$X$ logical of weight $4N/3$.
\emph{Graph sector.}
For $3\nmid N$, take $\mathbf{a}=\cz$: then $\mathbf{a}\Gam=0$ and $\mathbf{a}\cdot\cz=2N\ne0$, a graph-sector pure-$X$ logical of weight $2N$.
For $3\mid N$, $\cz\in\mathrm{rowspace}(\Gam)$ is orthogonal to every $\mathbf{a}\in\ker\Gam$, excluding graph-sector pure-$X$ logicals.
\end{proof}

\section{Proof details for logical free distance}\label{app:logical-free}
\begin{proof}[Proof of Theorem~\ref{thm:logical-free}, remaining parts]
For (i), the set minimized over in Eq.~\eqref{eq:logical-free} is a subset of that in Eq.~\eqref{eq:dfreedef}, so $\dfree\le d^{\log}$.
For the upper bound, choose $i$ with $\mu_{i\bmod p}\ne0$; the word with $\mathbf{a}=\ev_i$ has $\chi_\mu\ne0$ and weight $1+\deg(i)\le2R+1$.

For (ii), it remains to show $n_0\le H_R$.
Take a line word attaining $d^{\log}$.
If two consecutive sites of $\supp\mathbf{a}$ are more than $2R$ apart, split $\mathbf{a}$ there: by bandwidth $R$ the two pieces have disjoint radius-$R$ neighbourhoods, so their weights add, and by linearity of $\chi_\mu$ at least one piece has $\chi_\mu\ne0$.
That piece would be a lighter line word with $\chi_\mu\ne0$, contradicting minimality.
Thus consecutive sites of $\supp\mathbf{a}$ are at most $2R$ apart; there are at most $\wt(\mathbf{a})\le d^{\log}\le2R+1$ of them, so they span at most $4R^2$, and adding $R$ at each end for $\mathbf{a}\Ginf$ gives $\ell\le4R^2+2R+1=H_R$.
The same argument without the character constraint gives $\ell_f\le H_R$.
Since $2Rd^{\log}\le4R^2+2R$, also $n_0\le H_R$.

For (iii), every nonzero element of $\Cc_N$ is a multiple of $\bc_N$, so $d_{\min}(\Cc_N)=N\wt(\mu)$, and Proposition~\ref{prop:dclass} gives
\begin{equation}
 \dcl\ge\left\lceil\frac{N\wt(\mu)}{2R+1}\right\rceil\ge d^{\log}
\end{equation}
under the stated condition.
With (ii), Proposition~\ref{thm:t3} gives $d=\min(\dgr,\dcl)=d^{\log}$.

For (iv), first suppose that $\dfree<d^{\log}$.
A line word attaining $\dfree$ must have $\chi_\mu=0$, otherwise contradicting the definition of $d^{\log}$.
For $n=pN\ge H_R\ge\ell_f$, its fold is a nonzero element of $\VQ$ of weight $\dfree<d$, so the code is degenerate.
Conversely, suppose the code is degenerate.
A nonzero element of $\VQ$ of weight below $d=d^{\log}$ can then be cut open by the gap argument in the proof of (ii); the resulting nonzero line word has the same weight, so $\dfree<d^{\log}$.
\end{proof}

\section{Fixed-field numerical evidence}\label{app:fixedq}
Table~\ref{tab:bands} lists explicit bands and their eventual uniformity $m=\dfree-1$ (Corollary~\ref{thm:t2}); each $\dfree$ is exact, computed by an integer program on the line.
At $R=4$, the bands for $q=7,11,13,17$ reach the bound $2R=8$.
\begin{table}[htbp]
\caption{Explicit bands and their uniformity $m=\dfree-1$.
Each tuple lists $((\Ginf)_{i,i+1},\dots,(\Ginf)_{i,i+R})$; for $p=2$, the first tuple is for even $i$ and the second for odd $i$.}\label{tab:bands}
\begin{ruledtabular}
\begin{tabular}{ccclc}
$q$ & $R$ & $p$ & edge weights & $m$\\
\hline
3 & 2 & 2 & $(1,1)$, $(1,2)$ & 4\\
3 & 3 & 1 & $(1,1,2)$ & 5\\
3 & 4 & 1 & $(0,1,1,2)$ & 6\\
3 & 5 & 2 & $(0,1,1,1,1)$, $(2,2,0,2,2)$ & 8\\
5 & 4 & 1 & $(1,1,2,3)$ & 7\\
7 & 4 & 2 & $(1,1,2,4)$, $(1,5,2,6)$ & 8\\
11 & 4 & 1 & $(1,4,6,3)$ & 8\\
13 & 4 & 1 & $(9,6,1,10)$ & 8\\
17 & 4 & 1 & $(1,2,3,1)$ & 8
\end{tabular}
\end{ruledtabular}
\end{table}

\section{A code family with growing gate range}\label{app:shor}
Here we give a construction showing that the code distance can grow with the system size
once the gate range is not constant.

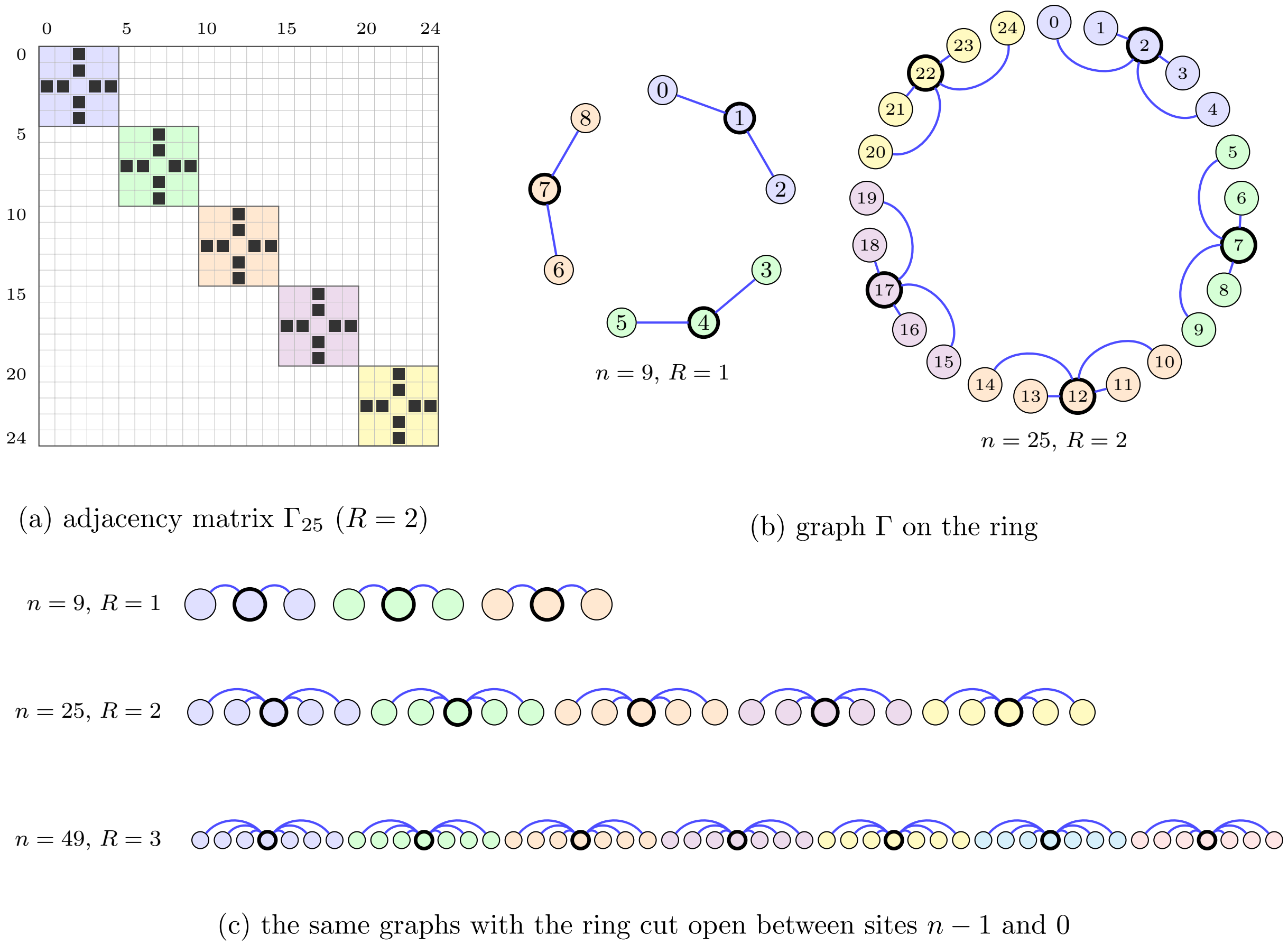
\begin{figure}[t]
  \centering
  \begin{minipage}[c]{0.36\textwidth}
    \centering
    \begin{tikzpicture}[x=0.2cm,y=0.2cm,every node/.style={font=\scriptsize}]
      \foreach \b in {0,...,4}{
        \edef\bcol{\ifcase\b\space blue!12\or green!16\or orange!18\or violet!14\or yellow!30\or cyan!14\or red!10\fi}
        \fill[\bcol] (5*\b,-5*\b) rectangle (5*\b+5,-5*\b-5);}
      \foreach \b in {0,...,4}{
        \pgfmathtruncatemacro{\c}{5*\b+2}
        \foreach \k in {0,...,4}{
          \pgfmathtruncatemacro{\j}{5*\b+\k}
          \ifnum\j=\c\else
            \fill[black!80] (\j+0.12,-\c-0.12) rectangle (\j+0.88,-\c-0.88);
            \fill[black!80] (\c+0.12,-\j-0.12) rectangle (\c+0.88,-\j-0.88);
          \fi}}
      \draw[black!25,very thin,step=1] (0,0) grid (25,-25);
      \foreach \b in {0,...,4}{\draw[black!60,thin] (5*\b,-5*\b) rectangle (5*\b+5,-5*\b-5);}
      \draw[black!70] (0,0) rectangle (25,-25);
      \foreach \i in {0,5,10,15,20,24}{
        \node[font=\tiny,anchor=south] at (\i+0.5,0.1) {\i};
        \node[font=\tiny,anchor=east] at (-0.1,-\i-0.5) {\i};}
    \end{tikzpicture}\\[0.4em]
    {\footnotesize (a) adjacency matrix $\Gam_{25}$ ($R=2$)}
  \end{minipage}\hfill
  \begin{minipage}[c]{0.62\textwidth}
    \centering
    \begin{tikzpicture}[every node/.style={font=\scriptsize},
      edge/.style={blue!70,line width=.8pt},
      centre/.style={line width=1.3pt}]
      \begin{scope}
        \foreach \i/\bcol in {0/blue!12,1/blue!12,2/blue!12,
                              3/green!16,4/green!16,5/green!16,
                              6/orange!18,7/orange!18,8/orange!18}{
          \node[circle,draw,fill=\bcol,inner sep=1.3pt]
            (u\i) at ({90-\i*360/9}:1.5) {\i};}
        \foreach \c in {1,4,7}{
          \node[circle,draw,centre,fill=none,inner sep=1.3pt] at (u\c) {\phantom{0}};
          \pgfmathtruncatemacro{\l}{\c-1}\pgfmathtruncatemacro{\r}{\c+1}
          \draw[edge] (u\c) -- (u\l); \draw[edge] (u\c) -- (u\r);}
        \node at (0,-2.05) {$n=9$, $R=1$};
      \end{scope}
      \begin{scope}[xshift=4.9cm]
        \foreach \i in {0,...,24}{
          \pgfmathtruncatemacro{\b}{int(\i/5)}
          \edef\bcol{\ifcase\b\space blue!12\or green!16\or orange!18\or violet!14\or yellow!30\or cyan!14\or red!10\fi}
          \node[circle,draw,fill=\bcol,inner sep=0.6pt,minimum size=12pt,font=\tiny]
            (w\i) at ({90-\i*360/25}:2.35) {\i};}
        \foreach \b in {0,...,4}{
          \pgfmathtruncatemacro{\c}{5*\b+2}
          \node[circle,draw,centre,minimum size=12pt,inner sep=0pt] at (w\c) {};
          \pgfmathtruncatemacro{\la}{\c-1}\pgfmathtruncatemacro{\lb}{\c-2}
          \pgfmathtruncatemacro{\ra}{\c+1}\pgfmathtruncatemacro{\rb}{\c+2}
          \draw[edge] (w\c) -- (w\la); \draw[edge] (w\c) -- (w\ra);
          \draw[edge] (w\c) to[bend left=65] (w\lb);
          \draw[edge] (w\c) to[bend right=65] (w\rb);}
        \node at (0,-2.9) {$n=25$, $R=2$};
      \end{scope}
    \end{tikzpicture}\\[0.4em]
    {\footnotesize (b) graph $\Gam$ on the ring}
  \end{minipage}\\[1.2em]
  \begin{tikzpicture}[every node/.style={font=\scriptsize},
    edge/.style={blue!70,line width=.8pt},
    centre/.style={line width=1.3pt}]
    \foreach \y/\R/\sp/\ms/\lab in {0/1/0.62/11pt/{$n=9$, $R=1$},
                                   -1.35/2/0.46/9pt/{$n=25$, $R=2$},
                                   -2.95/3/0.28/6pt/{$n=49$, $R=3$}}{
      \pgfmathtruncatemacro{\L}{2*\R+1}
      \pgfmathtruncatemacro{\n}{\L*\L}
      \pgfmathtruncatemacro{\last}{\n-1}
      \node[anchor=east] at (-0.35,\y) {\lab};
      \foreach \i in {0,...,\last}{
        \pgfmathtruncatemacro{\b}{int(\i/\L)}
        \edef\bcol{\ifcase\b\space blue!12\or green!16\or orange!18\or violet!14\or yellow!30\or cyan!14\or red!10\fi}
        \pgfmathtruncatemacro{\isc}{(mod(\i,\L)==\R)?1:0}
        \ifnum\isc=1
          \node[circle,draw,centre,fill=\bcol,minimum size=\ms,inner sep=0pt] (x\i) at (\i*\sp,\y) {};
        \else
          \node[circle,draw,fill=\bcol,minimum size=\ms,inner sep=0pt] (x\i) at (\i*\sp,\y) {};
        \fi}
      \pgfmathtruncatemacro{\Nb}{\L-1}
      \foreach \b in {0,...,\Nb}{
        \pgfmathtruncatemacro{\c}{\b*\L+\R}
        \foreach \k in {1,...,\R}{
          \pgfmathtruncatemacro{\l}{\c-\k}\pgfmathtruncatemacro{\r}{\c+\k}
          \draw[edge] (x\c) to[bend right=50] (x\l);
          \draw[edge] (x\c) to[bend left=50] (x\r);}}
    }
  \end{tikzpicture}\\[0.4em]
  {\footnotesize (c) the same graphs with the ring cut open between sites $n-1$ and $0$}
  \caption{The generalized Shor construction.
    (a) The adjacency matrix $\Gam_{25}=I_5\otimes\Gam_{\mathrm{star}}$; dark cells are entries $1$;
    all other entries are $0$.
    (b) The resulting graphs for $n=9$ and $n=25$.
    (c) The graphs for $n=9,25,49$ with the ring cut open; the longest edge spans $R$ sites.
    Solid blue edges have weight $1$; node colors mark the blocks, and thick circles mark
    the centres, which form the support of $\bc$.}
  \label{fig:shor}
\end{figure}

For an integer $R\ge1$, place $n=(2R+1)^2$ qutrits on a ring and divide them into $2R+1$ blocks, with each block containing $2R+1$
consecutive sites.
The middle site of each block is its \emph{centre}.
The graph joins each centre to every other site of its block with weight $1$, so
$\Gam_n=I_{2R+1}\otimes\Gam_{\mathrm{star}}$ is block diagonal, with $\Gam_{\mathrm{star}}$ the
adjacency matrix of one block (Fig.~\ref{fig:shor}(a)).
Every edge joins sites at distance at most $R$ (Fig.~\ref{fig:shor}(b,c)), so $\Gam_n$ has
bandwidth $R$ and is prepared by $\mathrm{CZ}$ gates of range $R$ (Sec.~\ref{sec:range}).
The classical code $\Cc$ is spanned by the single vector $\bc=(0^R10^R)^{2R+1}$, which is $1$
exactly at the centres; hence $k=\dim\Cc=1$.

\begin{proposition}[Generalized Shor code]\label{prop:shor}
The CWS code $(\Gam_n,\Cc)$ defined above has parameters $[[(2R+1)^2,1,2R+1]]_3$ and gate
range $R$; hence $d=\sqrt n$.
It is locally Clifford equivalent to a generalized Shor code.
\end{proposition}
\begin{proof}
In the graph sector, $\mathbf{a}\cdot\bc\ne0$, so some centre $j$ has $a_j\ne0$.
Every other site $i$ of that block has $(\mathbf{a}\Gam_n)_i=a_j\ne0$, so $\dgr\ge2R+1$.
In the classical sector, the word $[\mathbf{a}\mid\mathbf{a}\Gam_n+s\bc]$ with $s\ne0$ is nonzero on every
block: on a block where $\mathbf{a}=0$, there is also $\mathbf{a}\Gam_n=0$ because no edge joins two blocks, while
$s\bc$ is nonzero at its centre.
Hence $\dcl\ge2R+1$.
Proposition~\ref{thm:t3} gives $d=\min(\dgr,\dcl)\ge2R+1$, and Theorem~\ref{cor:nogo} gives $d\le2R+1$.
For $s\in\mathbb F_3$, applying $F^\dagger$ to every non-centre qutrit maps the codeword $Z^{s\bc}\lvert G\rangle$ to
\begin{equation}\label{eq:shor-codeword}
 \bigotimes_{\mathrm{blocks}}\ \sum_{j\in\mathbb F_3}\omega^{sj}\lvert j\rangle^{\otimes(2R+1)}
\end{equation}
up to normalization (for the single-block transformation, see Refs.~\cite{RevisZakaryanRaissi2025,ZakaryanRevisRaissi2025}).
These are the codewords of Shor's nine-qubit code~\cite{shor1995}, generalized to qutrits and
to $2R+1$ blocks of $2R+1$ sites.
\end{proof}
The code is degenerate: for a non-centre site $i$ with block centre $j$, $c_i=0$, so the
weight-two operator $K_i=X_iZ_j$ lies in its stabilizer.
The graph state is therefore only $1$-uniform (every vertex has a neighbour), whereas the brickwall code of
Sec.~\ref{sec:example} is pure, with $d=m+1$.

\end{document}